\documentclass[reprint,nofootinbib,prd,preprintnumbers,superscriptaddress,floatfix]{revtex4-2}
\usepackage[utf8]{inputenc}
\usepackage{graphicx}
\usepackage{latexsym,amsmath,amssymb,url}
\usepackage{natbib}
\usepackage{microtype}
\usepackage{bbold}
\usepackage{slashed}
\usepackage{multirow}
\usepackage{tikz}
\usepackage{xcolor}
\usepackage{mathrsfs}  
\usetikzlibrary{shapes}
\usepackage{adjustbox}
\usepackage{braket}
\usepackage{quantikz}
\usepackage{placeins}
\usepackage{mathtools}
\usepackage{ninecolors}
\usepackage{booktabs}
\usepackage{orcidlink}
\usepackage{hyperref}
\hypersetup{unicode, pdfprintscaling=None, breaklinks, colorlinks=true,
  linkcolor=azure5, citecolor=azure5, filecolor=magenta, urlcolor=blue5}
\usepackage[capitalise]{cleveref}
\crefname{section}{Sec.}{Secs.}
\crefname{appendix}{App.}{Apps.}
\crefname{table}{Table}{Tables}

\newcommand{\FNAL}{Fermi National Accelerator Laboratory, Batavia, Illinois 60510, USA}
\newcommand{\SQMS}{Superconducting and Quantum Materials System Center (SQMS), Batavia, Illinois 60510, USA}
\newcommand{\PISA}{Dipartimento di Fisica dell'Universit\`a di Pisa and INFN -- Sezione di Pisa, Largo Pontecorvo 3, I-56127 Pisa, Italy}
\graphicspath{{figures/}{../figures/}}


\hypersetup{%
 bookmarksnumbered=true,
 pdftitle = {},
 pdfsubject = {},
 pdfauthor = {},
 pdfkeywords = {}
}

\let\Re\undefined

\newcommand{\ds}{\Sigma(36\times3)}
\newcommand{\dsa}{\Sigma(72\times3)}
\newcommand{\dsb}{\Sigma(216\times3)}

\DeclareMathOperator{\Tr}{Tr}

\DeclareMathOperator{\Re}{Re}

\newcommand{\Uct}[1]{\mathfrak{U}_{{\rm conj},#1}}
\newcommand{\Uc}{\mathfrak{U}_{\rm conj}}

\newcommand{\three}{\mathbf{3}}

\definecolor{vermillion}{RGB}{213,94,0}
\definecolor{cblue}{RGB}{0,114,178}
\definecolor{corange}{RGB}{230,159,0}
\definecolor{blgreen}{RGB}{0,158,115}
\definecolor{repurple}{RGB}{204,121,167}

\definecolor{mycolor}{RGB}{0,255,0}

\begin{document} 
\makeatletter\def\clubpenalty@ltx{10000}\def\widowpenalty@ltx{10000}\def\displaywidowpenalty@ltx{10000}\makeatother

\preprint{FERMILAB-PUB-26-0922-SQMS-STUDENT-T}

\title{Primitive Gates for \texorpdfstring{$\Sigma(36\times3)$}{Sigma(36x3)} on a Heterogeneous Qudit Architecture}
\author{Denis Bitnaya\,\orcidlink{0009-0005-6777-2878}}
\email{denis.bitnaya@phd.unipi.it}
\thanks{Corresponding author.}
\affiliation{\PISA}

\author{Henry Lamm\,\orcidlink{0000-0003-3033-0791}}
\email{hlamm@fnal.gov}
\affiliation{\FNAL}
\affiliation{\SQMS}

\author{Edison M.~Murairi\,\orcidlink{0000-0002-1639-6308}}
\affiliation{\FNAL}
\affiliation{\SQMS}

\date{\today}
\begin{abstract}
We construct the primitive gates for simulations of pure SU(3) gauge theory with the 108-element discrete subgroup $\ds$ on a register of a quheptacosadit ($d=27$) and a ququart ($d=4$). As native gates we take SNAP and displacement gates on each bosonic mode and, as the entangling gate, a joint SNAP gate on two modes. The multiplication gate needs this gate on two $d=27$ modes, which has not been demonstrated. We compile every piece into layers of these gates, with fidelities evaluated on 120 Fock levels. One Trotter step of a single plaquette then requires 2437 layers when the total infidelity of the compiled pieces is at most $10^{-3}$. These numbers set targets for hardware. With the fastest measured SNAP gates one Trotter step takes milliseconds, and a total error of 1\% per step requires a hardware error per layer of about $4\times10^{-6}$. For photon loss alone in the register that is acted on, this means a cavity lifetime of about 5~s at a layer time of $1.55~\mu$s, which assumes a simulated fast SNAP gate, and about 20~s if the idle registers lose photons at the same rate.
\end{abstract}
\maketitle

\section{Introduction}\label{sec:intro}
 Monte Carlo simulations of lattice gauge theories~\cite{Wilson:1974sk} with matter, such as quantum chromodynamics (QCD) at finite baryon density or in real time, face a sign problem~\cite{Gattringer:2016kco, Troyer:2004ge, deForcrand:2009zkb, Aarts:2015tyj, Nagata:2021ugx, Alexandru:2020wrj}.
Quantum simulations in the Hamiltonian formulation avoid this problem~\cite{Feynman:1981tf,Kogut:1974ag,Byrnes:2005qx,Banuls:2019bmf,Bauer:2022hpo,Bauer:2023qgm,DiMeglio:2023nsa}. The simulation requires the time evolution operator $U(t)=e^{-iHt}$, which can be approximated in various ways, e.g., by Trotterization~\cite{Lloyd:1996aai,Nielsen:2012yss}. Devices of the present Noisy Intermediate-Scale Quantum (NISQ) era are limited both in the number of qubits and in circuit depth~\cite{Preskill:2018jim}, so the number of gates per time step matters. For this reason, much work has gone into efficient encodings of gauge theories.

The gauge links carry an infinite-dimensional Hilbert space and have to be digitized, and there are many ways to do so~\cite{Zohar:2014qma,Klco:2019evd,Ciavarella:2021nmj,Raychowdhury:2019iki,Chandrasekharan:1996ih,Zache:2023dko,Haase:2020kaj,Buser:2020cvn}. One of them is the discrete subgroup approximation, which replaces the continuous gauge group by a discrete subgroup, such as $\mathbb{Z}_N$ for $U(1)$ and the crystal-like subgroups for non-Abelian groups~\cite{Petcher:1980cq,Bhanot:1981xp,Hackett:2018cel,Alexandru:2019nsa,Ji:2020kjk,Hartung:2022hoz,Carena:2022kpg,Assi:2024pdn,Mariani:2023eix}. Whether one Trotterizes or not, the time evolution can then be built from a small set of primitive gates on the gauge links: inversion $\mathfrak{U}_{-1}$, multiplication $\mathfrak{U}_\times$, trace $\mathfrak{U}_{Tr}$, the group Fourier transform $\mathfrak{U}_F$, and the phase gate $\mathfrak{U}_{\rm phase}$ for the kinetic term in the irrep basis~\cite{Lamm:2019bik}. They have been constructed for several discrete subgroups of SU($N$), mostly on qubits with fault-tolerant cost \mbox{estimates}~\mbox{\cite{Alam:2021uuq,Gustafson:2022xdt,Gustafson:2023kvd,Gustafson:2024kym,Perez:2025cxl,Gustafson:2026bkx,Lamm:2024jnl,Murairi:2024xpc}}.

In this work, we want to investigate $\ds$, the smallest crystal-like subgroup of SU(3)~\cite{Fairbairn:1964sga,Grimus:2010ak}. It has 108 elements and 14 irreducible representations. On qubits its 108 elements fit in 7 qubits, with 20 unused states. Writing each element as an ordered product of the powers of a strong generating set, with each power in its own register, instead takes 8 qubits, with 148 unused states~\cite{Gustafson:2024kym}. This encoding trades one qubit for a much simpler gate structure, because the primitive gates of $\ds$ are then built from those of its subgroups~\cite{Gustafson:2024kym}.

Qudits can give each link a local Hilbert space that matches the group. This reduces the number of entangling gates and of unphysical states. For $\ds$, the ordered-product encoding on a mixed register of 3 qutrits and 2 qubits already has no unused states~\cite{Gustafson:2024kym}. Merging these registers into one quheptacosadit ($d=27$) and one ququart ($d=4$) keeps this property, and most pieces of the primitive gates then act on a single qudit. The entangling gates are joint SNAP gates, between the two qudits of a link and, for the multiplication gate, between the $d=27$ qudits of two links. Qudit processors have been built with trapped ions~\cite{Ringbauer:2021lhi}, where a two-dimensional lattice gauge theory has been simulated~\cite{Meth:2023wzd}, and qudit simulations of gauge theories have been proposed for several platforms~\cite{Gustafson:2021qbt,Gonzalez-Cuadra:2022hxt,Zache:2023cfj,Popov:2023xft,Calajo:2024qrc,Illa:2024kmf}.
 Superconducting three-dimensional cavities offer long-lived bosonic modes with many Fock levels~\cite{Chakram:2020dgz,Roy:2024uro,Kim:2025ywx}, and superconducting radio-frequency (SRF) cavities reach photon lifetimes of up to seconds~\cite{Romanenko:2018nut}. With a transmon ancilla, the levels of such a mode are controlled by selective number-dependent arbitrary phase (SNAP) and displacement gates~\cite{Heeres:2015cnj,Krastanov:2015rkt,Fosel:2020oyj,Kurkcuoglu:2024cfv,Kurkcuoglu:2025gik} or by echoed conditional displacements (ECD)~\cite{Eickbusch:2021uod}, and hybrid oscillator-qubit processors have been proposed for simulating gauge fields~\cite{Crane:2024tlj,Liu:2024mbr}. Here we compile the primitive gates of $\ds$ on such a register into SNAP, displacement, and joint SNAP gates, and we count the layers that each primitive and one Trotter step require, as targets for~hardware.

We order our paper as follows. In \cref{sec:encoding}, we encode $\ds$ on this register~\cite{Luhn:2007uq,Grimus:2011fk,Grimus:2010ak}. \Cref{sec:generalized} defines the five primitive gates, and \cref{sec:qudits} the qudit gates, including the joint SNAP (JSNAP) gate on two cavities, and how we compile into them. In \cref{sec:inverse,sec:mult}, we build the inverse and multiplication gates from the chief series of $\ds$ and a conjugation gate controlled by the $d=4$ qudit. \Cref{sec:trace,sec:phase} show that the trace and phase gates are single JSNAP gates, and in \cref{sec:fourier} $\mathfrak{U}_F$ is a fast Fourier transform (FFT) along a chain of subgroups~\cite{Grimus:2010ak,Murairi:2024xpc,Moore:2003icv,Pueschel:1998zzo,Childs:2008shx,Beals:1997stoc,Diaconis:1990jams}. In \cref{sec:resources}, we give the number of layers of every primitive and of a Trotter step, and \cref{sec:hardware} compares them with present hardware. \Cref{sec:conclude} gives our outlook.

\section{Encoding on qudits}\label{sec:encoding}
Let us introduce the group we are interested in, $\Sigma(36\times3)$~\cite{Grimus:2010ak}. It is a discrete subgroup of SU(3) of order 108. Using the strong generating set of Ref.~\cite{Gustafson:2024kym} we can write a generic group element
\begin{equation}
    g=\omega^p C^q E^r V^s, \, 0\le p,q,r \le 2 ,\,  0 \le s \le 3 \, .
\end{equation}
In the defining representation of SU(3), which is the only one we need in this work, the generators are $\omega=e^{2\pi i/3}$~and
\begin{equation}
{\arraycolsep=1.6pt C=\begin{pmatrix}
    1 & 0 & 0 \\
    0 & \omega & 0 \\
    0 & 0 & \omega^2
\end{pmatrix},\; E=\begin{pmatrix}
    0 & 1 & 0 \\
    0 & 0 & 1 \\
    1 & 0 & 0
\end{pmatrix},\; V=\tfrac{1}{\sqrt{3}\,i}\begin{pmatrix}
    1 & 1 & 1 \\
    1 & \omega & \omega^2 \\
    1 & \omega^2 & \omega
\end{pmatrix}}.
\nonumber
\end{equation}
These generators build the group from its subgroups: the elements $\omega^p$ form $\mathbb{Z}_3$, $\omega^pC^q$ form $\mathbb{Z}_3\times\mathbb{Z}_3$, $\omega^pC^qE^r$ form $\Delta(27)$, and $\omega^pC^qE^rV^{2s}$ with $s=0,1$ form $\Delta(54)$.
We also need the reordering relations in order to understand the group's algebra~\cite{Gustafson:2024kym}
\begin{equation}
    EC=\omega C E \, , VC=EV \, , \qquad VE=C^2 V \, .\label{eq:reorder} 
\end{equation}
$\ds$ has 14 irreducible representations (irreps): four one-dimensional, eight three-dimensional, and two four-dimensional. They and the character table are given in Refs.~\cite{Grimus:2010ak,Gustafson:2024kym}.
The Hamiltonian we are interested in is the Kogut--Susskind Hamiltonian~\cite{Kogut:1974ag} for the pure gauge~theory
\begin{align}
H_{KS}=& -\beta_B\sum_{\Box}\sum_{g_1,\dots,g_4}\Re\Tr(g_1g_2g_3^{\dagger}g_4^{\dagger}) \nonumber\\
&\qquad\times\ket{g_1,g_2,g_3,g_4}\bra{g_1,g_2,g_3,g_4} \nonumber\\ 
&+\beta_E\sum_l\sum_{\gamma\in\Gamma}\sum_{g\in\ds}\big(\ket{g}\bra{g}-\ket{\gamma g}\bra{g}\big)_l\, ,
\label{eq:hks}
\end{align}
where $\beta_B$ and $\beta_E$ are the magnetic and electric couplings, the subscript $l$ denotes the link~\cite{Mariani:2023eix,Gustafson:2024kym}, and $\Gamma$ the set of 18 elements with $\Re\Tr g=1$.

On a quheptacosadit and a ququart we store the element $g=\omega^pC^qE^rV^s$ as
\begin{equation}
\ket{g}=\ket{a}_{27}\ket{b}_4\,,\qquad a=9p+3q+r\,,\quad b=s\,.
\label{eq:encoding}
\end{equation}
We also write $b=2b_1+b_0$, so that $V^b=V^{2b_1}V^{b_0}$ and $b_1$ and $b_0$ are the two qubits of the encoding of~\cite{Gustafson:2024kym}.
\section{Primitive gates}\label{sec:generalized}
The time evolution of a lattice gauge theory can be built from a small set of primitive gates~\cite{Lamm:2019bik}. This set does not depend on the theory or on the hardware, and it splits the circuit optimization into small parts.
Let us define the G-register, whose states $\ket{g}$ are labeled by $g\in G$. The inversion gate acts on a single register as
\begin{equation}
\mathfrak{U}_{-1}\ket{g}=\ket{g^{-1}} \, .
\end{equation}
The group multiplication acts on two G-registers where the target G-register is changed to the left product with the control G-register, 
\begin{equation}
    \mathfrak{U}_{\times}\ket{g}\ket{h}=\ket{g}\ket{gh} \, .
\end{equation}
The trace of a product of group elements enters the lattice Hamiltonian, and it can be implemented with a combination of $ \mathfrak{U}_{\times} $ and a single-register trace gate which is
\begin{equation}
    \mathfrak{U}_{Tr}(\theta)\ket{g} =e^{i\theta \Re\Tr g}\ket{g}\,. 
\end{equation}
We also need $\mathfrak{U}_F$~\cite{Beals:1997stoc,Hoyer:1997qc,Pueschel:1998zzo,Moore:2003icv}. With the Fourier transform $\hat \psi(\rho)=\sqrt{d_\rho/|G|}\,\sum_{g \in G}\psi(g)\rho(g)$ of a function $\psi$, where $d_\rho$ is the dimension of the irrep $\rho$, it acts as
\begin{equation}
    \mathfrak{U}_F \sum_{g \in G} \psi(g)\ket{g}=\sum_{\rho \in \hat G}\sum_{m,n} \hat \psi(\rho)_{mn}\ket{\rho, m, n} \,,
\end{equation}
with $m,n=1,\dots,d_\rho$. In this irrep basis the electric term of \cref{eq:hks} is diagonal, and the phase gate is~\cite{Lamm:2019bik}
\begin{align}
\mathfrak{U}_{\rm phase}(\theta)\ket{\rho,m,n}& =e^{i\theta  f(\rho)} \ket{\rho,m,n}\,,\nonumber\\ &f(\rho)= |\Gamma|-\frac{1}{d_\rho}\sum_{g\in\Gamma}\Tr\rho(g)\,.
\label{eq:uphase}
\end{align}

\section{Native qudit gates and compilation}\label{sec:qudits}
A qudit is the generalization of a qubit to $d$ levels~\cite{Wang:2020ife,Grassl:2002lsw}.
We name each qudit by its dimension with the Greek numeral, as for the quheptacosadit $\ket{a}_{27}$ and the ququart $\ket{b}_4$.
The generalized X gate and the generalized Hadamard gate~\cite{Gottesman:1998se,Wang:2020ife} are
\begin{equation}
    X_d\ket{j}=\ket{j+1 \bmod d} \,, \quad H_d\ket{j}=\frac{1}{\sqrt{d}}\sum_{i=0}^{d-1}\omega_d^{ij}\ket{i} \, ,
\end{equation}
with $\omega_d=e^{2\pi i/d}$, and we write $H_2$ and $H_3$ for $d=2$ and 3. We also use the swap $X_{(i,j)}$ of the two levels $i$ and $j$ of a qudit, and the controlled swap $\mathrm{C}X_{(i,j)}$, which applies $X_{(i,j)}$ only when a second qudit is in a given level. We write the control in upright type, $\mathrm{C}$, to keep it apart from the generator $C$ of $\ds$. On $\ket{a}_{27}$ we act on the base-3 digits $(p,q,r)$ of \cref{eq:encoding} with
\begin{equation}
    X_x\ket{x}=\ket{x+1}\,,\quad \mathrm{SUM}_{xy}\ket{x}\ket{y}=\ket{x}\ket{y+x}\,,
    \label{eq:digit_gates}
\end{equation}
modulo 3,
where the digit $y$ may belong to a second register. A gate on one digit, such as $H_3$ on $p$, is the corresponding unitary on the 27 levels.
The other useful gates are SNAP and displacement gates~\cite{Krastanov:2015rkt,Heeres:2015cnj}, which are given by
\begin{equation}
    S(\vec\theta) =\sum^{d-1}_{j=0} e^{i \theta_j}\ket{j}\bra{j}
\end{equation}
and 
\begin{equation}
    D(\alpha)=e^{( \alpha \hat a^{\dagger}-\alpha^{\star}\hat a )} \, .
\end{equation} 
The SNAP gate adds a phase to each level, and the displacement creates a coherent state, $D(\alpha)\ket{0}=\ket{\alpha}$.
For two cavities we will also use the JSNAP
\begin{equation}
    S(\vec\theta)=\sum_{a=0}^{d_a-1}\sum_{b=0}^{d_b-1} e^{i\theta_{a,b}}\ket{a}\bra{a}\otimes\ket{b}\bra{b} \, ,
    \label{eq:joint_snap}
\end{equation}
whose phases depend on the Fock numbers of both modes. A SNAP on one cavity controlled by the value of the other is the special case $\theta_{a,b}=\theta_a\delta_{b,v}$, with $v$ the control value. Alternating JSNAPs with displacements $D(\alpha_k)$ on the first cavity produces $\sum_b\ket{b}\bra{b}\otimes U_b$, so a gate controlled by the value of the second cavity can be compiled as a single circuit in which the four $U_b$ share the $D(\alpha_k)$. This requires an ancilla transmon dispersively coupled to both cavities~\cite{Wang:2016rjg,Rosenblum:2017iut,Xu:2020erx}, with cross-Kerr shifts large enough to resolve every pair $(a,b)$. We assume this throughout. The two modes need not be in separate cavities. They can also be two modes of one multimode cavity coupled to the same transmon~\cite{Chakram:2020dgz,Kim:2025ywx}.
\begin{figure}[t]
\centering
\includegraphics[width=\linewidth]{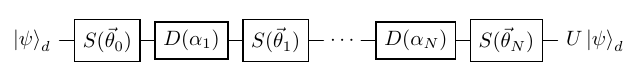}
\caption{Compilation ansatz: $U$ is approximated by an initial SNAP $S(\vec\theta_0)$ followed by $N$ layers, each $D(\alpha_k)$ and a~SNAP~$S(\vec\theta_k)$.}
\label{fig:snap_displacement}
\end{figure}
We decompose each piece $U_t$ of the primitive gates into the SNAP--displacement (SNAP-D) layers of \cref{fig:snap_displacement},
\begin{equation}
    U_t\simeq U_c=S(\vec\theta_N)D(\alpha_N)\cdots S(\vec\theta_1)D(\alpha_1)S(\vec\theta_0)\, .
\end{equation}
A circuit with $N$ layers thus has $N$ displacements and $N+1$ SNAP gates, and we count the initial SNAP with the first layer. We take each $\alpha_k$ real, since $e^{i\phi\hat n}D(r)e^{-i\phi\hat n}=D(re^{i\phi})$ moves a phase of $\alpha_k$ into the neighboring SNAP gates.
In order to compile a target unitary $U$ on the $d$ logical levels of a cavity~\cite{Krastanov:2015rkt,Fosel:2020oyj,Job:2023huu,Bornman:2024qdm,Kurkcuoglu:2024cfv}, we let the SNAP phases act on the lowest $d+8$ Fock levels and maximize the gate fidelity
\begin{equation}
    F=\frac{1}{d^2}\left|\mathrm{Tr}\left(U^{\dagger}\Pi\, U_c\Pi\right)\right|^2 \, ,
    \label{eq:fidelity}
\end{equation}
where $U_c$ is the compiled circuit acting on the cavity and $\Pi$ projects on the logical levels (cf.\ Ref.~\cite{Pedersen:2007fid}). Population left above level $d-1$ at the end of the circuit therefore counts as an error. The eight guard levels above the logical ones give the displacements room to move population during the circuit, and their SNAP phases are free parameters that bring it back. We call $\mathcal{I}=1-F$ the infidelity of the circuit. All fidelities reported in this paper are evaluated with the circuit acting on 120 Fock levels.

We find the circuit at a given depth $N$ by starting all $N$ layers at once from 16 random seeds, with the SNAP phases drawn uniformly from $[0,2\pi)$ and the real displacements from a normal distribution of standard deviation 0.6. Each start runs 1500 \textsc{Adam}~\cite{Kingma:2014vow} steps with a learning rate of 0.02 and cosine decay, followed by up to 3000 \textsc{L-BFGS}~\cite{Liu:1989lbfgs} iterations, and we keep the best circuit. We then optimize the best circuits again on 48 levels, and we also reach larger depths by inserting layers close to the identity at random positions into a shorter circuit and optimizing all layers. Some pieces, among them $X_4^2$ on $\ket{b}_4$ and the stages $\mathrm{DFT}_{\Delta(54)}$ and $\mathrm{DFT}_{\ds}$, come instead from an earlier compilation that adds one layer at a time, close to the identity, and optimizes all layers after each addition. The source of every circuit is listed in the repository (Data availability).

During the optimization we compute $F$ on fewer levels. The first stage adds the infidelities on $d+8$ and on 64 levels, and the later stages use 48 or 64 levels. To keep the circuit away from this cut, we add the population in the four highest of these levels to the cost function.

In a last step we refine the circuits of the multi-restart compiler with a \textsc{Levenberg--Marquardt} optimizer~\cite{Levenberg:1944qam,Marquardt:1963siam}. It~\mbox{minimizes}
\begin{equation}
    R=\frac{1}{d}\left\|U_c\Pi-e^{i\phi}\,U\Pi\right\|^2
    \label{eq:lm}
\end{equation}
over the circuit parameters and the global phase $\phi$, with $U_c$ acting on 64 levels. $R$ equals $\mathcal{I}$ to leading order and includes the population that leaks out of the logical levels. The damping starts at $10^{-6}$, and it is divided by 3 after an accepted step and multiplied by 4 after a rejected one. At fixed depth this typically lowers $\mathcal{I}$ substantially compared with \textsc{L-BFGS}. The optimizer stops when $R$ falls below $10^{-11}$ or after eight minutes.
\section{The inverse gate}\label{sec:inverse}
\begin{figure*}[t]
\centering
\includegraphics{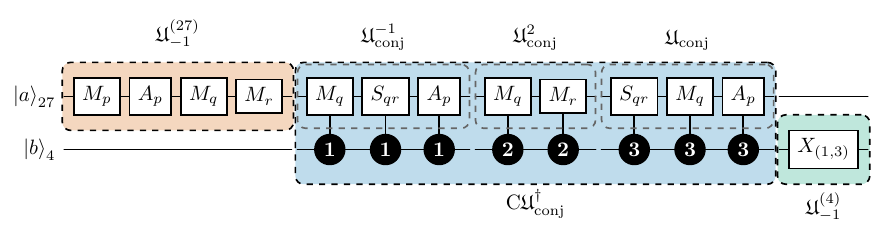}
\caption{Inverse gate $\mathfrak{U}_{-1}$ of \cref{eq:uinv} on $\ket{a}_{27}\ket{b}_4$, written with the digit gates of \cref{eq:pt}. A black disc with value $v$ applies its gate only when $\ket{b}_4$ is in level $v$. We compile $\mathfrak{U}_{-1}^{(27)}$, the joint circuit $\mathrm{C}\Uc^{\dagger}$, and $\mathfrak{U}_{-1}^{(4)}$.}
\label{fig:inverse_full}
\end{figure*}
The inverse can be written directly as a permutation of the 108 states. For each value of $\ket{b}_4$ it permutes the levels of $\ket{a}_{27}$, which takes 60 $\mathrm{C}X_{(i,j)}$ on $\ket{a}_{27}$ and one $X_{(1,3)}$ on $\ket{b}_4$. Compiled swap by swap, this takes 61 pieces, and it could also be compiled as one joint circuit, like $\mathrm{C}\Uc$ below. We instead follow Ref.~\cite{Gustafson:2024kym}, which on qubits inverts each generator power and then moves the power of $V$ past the others, and we obtain this structure from the chief series of $\ds$.

A chief series of a group $G$ is a longest chain of subgroups that are each normal in $G$. For $\ds$ it is
\begin{equation}
\{e\} \triangleleft \mathbb{Z}_3\triangleleft \Delta(27) \triangleleft \Delta(54) \triangleleft \ds \,.
\label{eq:principal}
\end{equation}
In principle, the strategy is to construct the inversion circuit recursively down the normal subgroups in the chief series.
Note that we will find that the inversion operation for $\Delta(27)$ may be identified directly, and consequently we do not need to continue the recursion further.

Given a normal subgroup $K$ of $G$, every $g\in G$ can be written as $g=ht$ with $h\in K$ and $t$ a representative of the coset $Kg$. With the conjugation $\Uct{t}(h)=t\,h\,t^{-1} \in K$ the inverse is
\begin{equation}
    g^{-1}=t^{-1}h^{-1}=\Uct{t^{-1}}(h^{-1})\,t^{-1}\,.
    \label{eq:ginv}
\end{equation}
We therefore introduce the conjugation operation as
\begin{equation}
    \Uct{t}\ket{h}=\ket{t\,h\,t^{-1}} \, .
    \label{eq:uconj}
\end{equation}
From the chief series of \cref{eq:principal} we take $K=\Delta(27)$, so that $h=\omega^pC^qE^r$ is stored on $\ket{a}_{27}$ and $t=V^b$ on $\ket{b}_4$. We write $\Uc$ for the conjugation by $V$, so that $\Uc^{b}$ is the conjugation by $V^b$ and $\Uc^4=\mathbb{1}$.

On $\ket{a}_{27}$ all pieces of the inverse are permutations of the 27 levels. We build them from three permutations of the digits $(p,q,r)$,
\begin{align}
    S_{qr}\ket{p,q,r}&=\ket{p,r,q}\,, \nonumber\\
    M_{q}\ket{p,q,r}&=\ket{p,2q,r}\,, \nonumber\\
    A_{p}\ket{p,q,r}&=\ket{p+qr,q,r}\,,
    \label{eq:pt}
\end{align}
where $\ket{p,q,r}$ is the level of \cref{eq:encoding}, and $M_p$ and $M_r$ are defined like $M_q$. $S_{qr}$ is the product of the nine swaps $X_{(i,j)}$ that exchange the levels with $q\neq r$.

From the reordering relations of \cref{eq:reorder} the inverse needs three maps,
\begin{align}
    h^{-1}&=\omega^{2p+qr}C^{2q}E^{2r}\,, \nonumber\\
    t^{-1}&=V^{-b}=V^{3b}\,, \nonumber\\
    \Uc(h)&=VhV^{-1}=\omega^{p+2qr}C^{2r}E^q \,.
    \label{eq:three_maps}
\end{align}
For $g=hV^b$, \cref{eq:ginv} applies $\Uc^{-b}$ to $h^{-1}$. With the controlled conjugation
\begin{equation}
    \mathrm{C}\Uc\equiv\sum_{b=0}^{3}\Uc^{b}\otimes\ket{b}\bra{b}_4
    \label{eq:cuconj}
\end{equation}
the inverse gate is
\begin{equation}
    \mathfrak{U}_{-1}=\mathfrak{U}_{-1}^{(4)}\,\mathrm{C}\Uc^{\dagger}\,\mathfrak{U}_{-1}^{(27)}\,,
    \label{eq:uinv}
\end{equation}
where $\mathfrak{U}_{-1}^{(27)}$ and $\mathfrak{U}_{-1}^{(4)}$ are the maps $h\to h^{-1}$ and $t\to t^{-1}$ of \cref{eq:three_maps}, drawn with the gates of \cref{eq:pt} in \cref{fig:inverse_full}. We compile each of the three pieces into SNAP-D layers, and $\mathrm{C}\Uc^{\dagger}$ as one circuit with JSNAP gates (\cref{sec:qudits}), with the same depth and fidelity as $\mathrm{C}\Uc$.

\begin{figure}[t]
\centering
\includegraphics[width=\linewidth]{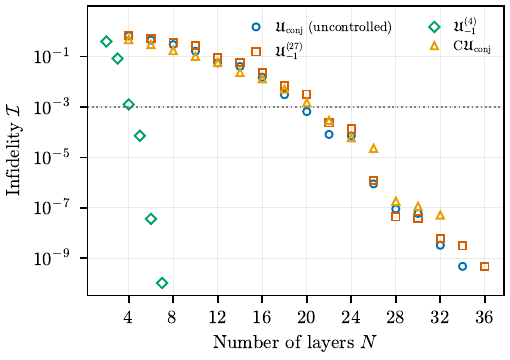}
\caption{Infidelity of the pieces of $\mathfrak{U}_{-1}$: $\mathfrak{U}_{-1}^{(27)}$ on $\ket{a}_{27}$, $\mathfrak{U}_{-1}^{(4)}$ on $\ket{b}_4$, and the joint circuit $\mathrm{C}\Uc$ of \cref{eq:cuconj}, with $\mathcal{I}$ over all 108 states. The uncontrolled $\Uc$ on $\ket{a}_{27}$ is shown for~reference.}
\label{fig:infid_inverse}
\end{figure}

The infidelity $\mathcal{I}$ of the compiled pieces versus the number of layers $N$ is shown in \cref{fig:infid_inverse}. $\Uc$ and $\mathfrak{U}_{-1}^{(27)}$ reach $\mathcal{I}\le10^{-3}$ at $N=20$ and $N=22$, and $\mathrm{C}\Uc$ at $N=22$, only two layers more than $\Uc$ alone. The swap $\mathfrak{U}_{-1}^{(4)}$ needs five layers.
\section{The multiplication gate}\label{sec:mult}
\begin{figure}[t]
\centering
\includegraphics{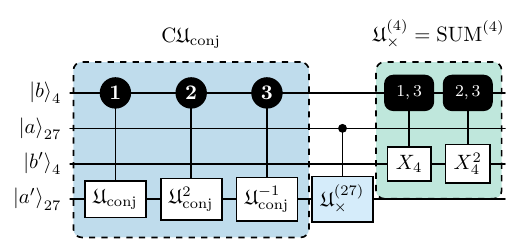}
\caption{Multiplication gate $\mathfrak{U}_\times\ket{g}\ket{g'}=\ket{g}\ket{gg'}$. A black box with a set of values applies its gate when $\ket{b}_4$ is in one of~them.}
\label{fig:mult_decomp}
\end{figure}

\begin{figure}[t]
\centering
\includegraphics[width=\linewidth]{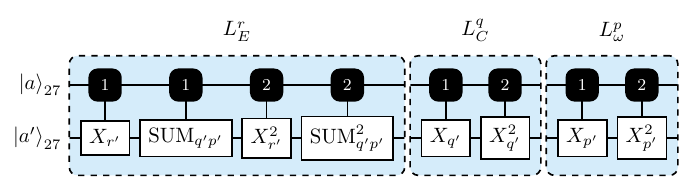}
\caption{Multiplication $\mathfrak{U}_\times^{(27)}$ on the $d=27$ qudits, which realizes \cref{eq:hh}. A black box with value $v$ applies its gate when the digit of $\ket{a}_{27}$ named in the group label, $r$, $q$, or $p$, equals $v$, which holds on nine levels.}
\label{fig:mult_d27}
\end{figure}

We now focus on the multiplication gate $ \mathfrak{U}_{\times}$. As for the inverse gate, $\mathfrak{U}_\times$ could be written as a sequence of $\mathrm{C}X_{(i,j)}$. Using the conjugation $\Uct{t}$ of \cref{eq:uconj} instead, the multiplication has the structure
\begin{equation}
    g\,g'=h\,t\,h'\,t'=h\,(t\,h'\,t^{-1})\,t\,t'=h\,\Uct{t}(h')\,t\,t'\,.
\end{equation}
Thus $\mathfrak{U}_\times$ first applies $\mathrm{C}\Uc$ of \cref{eq:cuconj} to $\ket{b}_4\ket{a'}_{27}$. It then multiplies $\ket{a'}_{27}$ from the left by $h$, controlled by $\ket{a}_{27}$, and adds $b$ to $b'$ modulo 4 (\cref{fig:mult_decomp}).
Next, we need the multiplication rule for $h$ and $h'$,
\begin{equation}
			h\cdot h'=  \omega^{p} C^{q} E^{r} \omega^{p'} C^{q'}E^{r'}= \omega^{p+p'+rq'}C^{q+q'}E^{r+r'}
\label{eq:hh}
\end{equation}
After $\mathrm{C}\Uc$, the multiplication splits into one gate on the two $d=4$ qudits and one on the two $d=27$ qudits. Since $V^4=1$, the labels $b$ add modulo 4, and the gate on the ququarts is therefore the addition modulo 4, $\mathfrak{U}_\times^{(4)}=\mathrm{SUM}^{(4)}$. It is a shift $X_4$ on $\ket{b'}_4$ when $b$ is odd, followed by $X_4^2$ when $b\geq2$ (\cref{fig:mult_decomp}).
Now we turn to the $d=27$ multiplication gate $\mathfrak{U}_\times^{(27)}$. We multiply $\ket{a'}_{27}$ from the left first by $E^r$, then by $C^q$, and then by $\omega^p$, each step controlled by one digit of $\ket{a}_{27}$ (\cref{fig:mult_d27}). From \cref{eq:hh}, a left multiplication $L_x:h'\to x\,h'$ by one generator changes the digits $(p',q',r')$ of $\ket{a'}_{27}$ as
\begin{align}
L_\omega&=X_{p'}:&&p'\to p'+1\,,\nonumber\\
L_C&=X_{q'}:&&q'\to q'+1\,,\nonumber\\
L_E&=X_{r'}\,\mathrm{SUM}_{q'p'}:&&p'\to p'+q',\ r'\to r'+1\,,
\label{eq:lx}
\end{align}
with the other digits unchanged.
The piece $L_x^{y}$ applies $L_x$ when the digit $y$ of $\ket{a}_{27}$ is 1 and $L_x^2=L_x^{-1}$ when it is 2. The pieces $L_C^{q}$ and $L_\omega^{p}$ are therefore $\mathrm{SUM}_{qq'}$ and $\mathrm{SUM}_{pp'}$, and $L_E^{r}$ has to act first, since it reads the digit $q'$.

\begin{figure}[t]
\centering
\includegraphics[width=\linewidth]{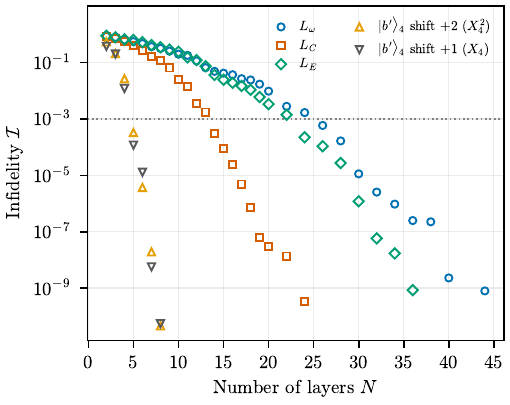}
\caption{Infidelity of the compiled pieces of $\mathfrak{U}_\times$. The pieces $L_\omega$, $L_C$, and $L_E$ are compiled without control; in $\mathfrak{U}_\times$ they act controlled by a digit of the second register (\cref{sec:hardware}). The conjugation step of $\mathfrak{U}_\times$ uses the joint circuit $\mathrm{C}\Uc$ of \cref{fig:infid_inverse}.}
\label{fig:infid_multiplication}
\end{figure}

\Cref{fig:infid_multiplication} shows the infidelities of these pieces. The permutations $L_\omega$ and $L_E$ reach $\mathcal{I}\le10^{-3}$ at $N=26$ and $N=24$, and $L_C$ at $N=14$. The shifts $X_4$ and $X_4^2$ on $\ket{b'}_4$ need five layers each.

We have also compiled one controlled piece as a single circuit with the JSNAP of \cref{eq:joint_snap} on the two $d=27$ cavities (\cref{sec:hardware}): $L_\omega$ controlled by the digit $p$, with shared $D(\alpha_k)$ and two sets of SNAP phases, one for the nine control levels with $p=v$ and one for the other 18. On the controlled block it reaches $\mathcal{I}\le10^{-2}$ at $N=22$ and $\mathcal{I}\le10^{-3}$ at $N=26$, compared with $N=20$ and $N=26$ for the uncontrolled piece, and the identity block is reproduced with $\mathcal{I}<10^{-4}$ at these depths. This supports, but does not prove, the assumption of \cref{tab:data} that the other controlled pieces need the depth of the uncontrolled ones. Whether such a gate is practical, or whether another scheme, such as mapping the control digit onto the ancilla transmon, needs fewer layers, is left for~future~work.
\section{The trace gate}\label{sec:trace}
\begin{figure}[t]
\centering
\includegraphics{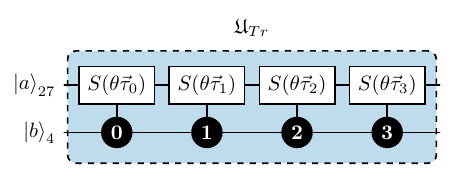}
\caption{Trace gate $\mathfrak{U}_{Tr}(\theta)$.}
\label{fig:trace}
\end{figure}

The trace gate $\mathfrak{U}_{Tr}(\theta)$ is diagonal in the group-element basis. The 14 conjugacy classes of $\ds$~\cite{Grimus:2010ak} take only seven values of $\Re\Tr g$, and we list them in \cref{tab:trace}. For each value of $b$, $\Re\Tr g$ is a function of $a$ alone, so we can write
\begin{equation}
\mathfrak{U}_{Tr}(\theta)=\sum_{b=0}^{3}S\big(\theta\,\vec\tau_b\big)\otimes\ket{b}\bra{b}_4\,,
\label{eq:utr}
\end{equation}
where the vector $\vec\tau_b$ holds $\Re\Tr g(a,b)$ for $a=0,\dots,26$, and $g(a,b)$ is the element encoded on $\ket{a}_{27}\ket{b}_4$. This is four SNAP gates on $\ket{a}_{27}$ controlled by the value of $\ket{b}_4$ (\cref{fig:trace}), which together form a single JSNAP of \cref{eq:joint_snap}.
\begin{table}[t]
\caption{Values of $\Re\Tr g$ on the conjugacy classes of $\ds$, labeled as in Ref.~\cite{Grimus:2010ak}, the values of $b$ on which they occur, and the number of elements with each value.}
\label{tab:trace}
\begin{tabular}{cccc}
\hline\hline
$\Re\Tr g$ & classes & $b$ & elements\\ \hline
$3$ & $\mathbb{C}_1$ & 0 & 1 \\
$-3/2$ & $\mathbb{C}_2,\,\mathbb{C}_3$ & 0 & 2 \\
$0$ & $\mathbb{C}_4,\,\mathbb{C}_5$ & 0 & 24 \\
$-1$ & $\mathbb{C}_6$ & 2 & 9 \\
$1/2$ & $\mathbb{C}_7,\,\mathbb{C}_8$ & 2 & 18 \\
$1$ & $\mathbb{C}_9,\,\mathbb{C}_{12}$ & 1, 3 & 18 \\
$-1/2$ & $\mathbb{C}_{10},\,\mathbb{C}_{11},\,\mathbb{C}_{13},\,\mathbb{C}_{14}$ & 1, 3 & 36 \\
\hline\hline
\end{tabular}
\end{table}
\section{The Fourier transform gate}\label{sec:fourier}
The quantum Fourier transform for $\ds$ on a register of qutrits and qubits was given in Ref.~\cite{Murairi:2024xpc}. In this section we construct it on our register of larger qudits.

We build the FFT along a chain of subgroups~\cite{Diaconis:1990jams,Moore:2003icv}, starting with $\Delta(27)$. We write $\mathfrak{U}_F^{G}$ for the Fourier transform over a group $G$ of the chain, so that $\mathfrak{U}_F=\mathfrak{U}_F^{\ds}$. The chain is
\begin{equation}
\mathbb{Z}_3\times\mathbb{Z}_3\subset\Delta(27)\subset\Delta(54)\subset\ds\,,
\label{eq:fftchain}
\end{equation}
where $\mathbb{Z}_3\times\mathbb{Z}_3$ is generated by $\omega$ and $C$. Unlike the subgroups of \cref{eq:principal}, it is not normal in $\ds$, since $VCV^{-1}=E$.
\begin{figure}[t]
\centering
\includegraphics{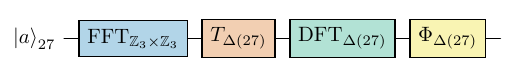}
\caption{Circuit implementation of $\mathfrak{U}_F^{\Delta(27)}$.}
\label{fig:fft_delta27}
\end{figure}

\Cref{tab:fft} lists the stages of the three transforms as gates on $\ket{a}_{27}$ and $\ket{b}_4$, each with its control. For $\Delta(27)$ none of the stages is controlled, and
\begin{equation}
   \mathfrak{U}_F^{\Delta(27)}=\Phi_{\Delta(27)}\,\mathrm{DFT}_{\Delta(27)}\,T_{\Delta(27)}\,\mathrm{FFT}_{\mathbb{Z}_3\times\mathbb{Z}_3}\,.
\end{equation}
The twiddle is $T_{\Delta(27)}=A_q$, where
\begin{equation}
   A_q\ket{p,q,r}=\ket{p,q+pr,r}
\end{equation}
adds the product of the other two digits to $q$, as $A_p$ of \cref{eq:pt} does for $p$. The final phase gate $\Phi_{\Delta(27)}$ multiplies $\ket{p,q,r}$ by $\omega^{2pqr}$. Being diagonal, it is a single SNAP on $\ket{a}_{27}$. The circuit of $\mathfrak{U}_F^{\Delta(27)}$ on $\ket{a}_{27}$ is shown in \cref{fig:fft_delta27}.
\begin{table}[t]
\caption{Stages of the Fourier transforms on the digits $p,q,r$ of $\ket{a}_{27}$ and the bits $b_1,b_0$ of $\ket{b}_4$. Each stage applies the gate in the last column when its control holds. Each compiled piece is one unitary on $\ket{a}_{27}$ or on $\ket{b}_4$. A condition on the same qudit is part of that unitary, and a condition on the other qudit is a control (\cref{sec:qudits}). $H_2$ and $H_3$ are defined in \cref{sec:qudits}, $M_q$ and $M_r$ in \cref{eq:pt}, $V$ in \cref{sec:encoding}, and $A_q$, $Z_{(2)}$, $Z$, $P$, $U$, and $\bar V$ in the text below.}
\label{tab:fft}
\begin{tabular}{llll}
\hline\hline
group & stage & control & gate\\ \hline
$\Delta(27)$ & $\mathrm{FFT}_{\mathbb{Z}_3\times\mathbb{Z}_3}$ & -- & $H_3$ on $p$ and $q$\\
 & $T_{\Delta(27)}$ & -- & $A_q$\\
 & $\mathrm{DFT}_{\Delta(27)}$ & -- & $H_3$ on $r$\\
 & $\Phi_{\Delta(27)}$ & -- & phase $\omega^{2pqr}$\\ \hline
$\Delta(54)$ & $T_{\Delta(54)}$ & $b_1=1$ & $M_q$\\
 & & $p=0,\ b_1=1$ & $M_r$\\
 & $\mathrm{DFT}_{\Delta(54)}$ & -- & $H_2$ on $b_1$\\
 & $\Phi_{\Delta(54)}$ & $b_1=1$ & $Z_{(2)}$ on $p$\\
 & & $p=0,\ b_1=1$ & $Z_{(2)}$ on $q$\\
 & & $p=q=0,\ b_1=1$ & $Z_{(2)}$ on $r$\\ \hline
$\ds$ & $T_{\ds}$ & $b_1=1$ & $P$ on $b_0$\\
 & & $p=0,\ b_0=1$ & $U$ on $(q,r)$\\
 & & $p=1,\ b_0=1$ & $iV$ on $q$\\
 & & $p=2,\ b_0=1$ & $i\bar V$ on $q$\\
 & $\mathrm{DFT}_{\ds}$ & -- & $H_2$ on $b_0$\\
 & $\Phi_{\ds}$ & $b_1=1$ & $Z$ on $b_0$\\
\hline\hline
\end{tabular}
\end{table}
The next step is the FFT for $\Delta(54)$.
\begin{figure}[t]
\centering
\includegraphics{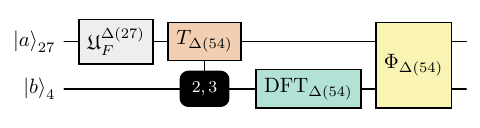}
\caption{Circuit implementation of $\mathfrak{U}_F^{\Delta(54)}$.}
\label{fig:fft_delta54}
\end{figure}
It starts with $\mathfrak{U}_F^{\Delta(27)}$, so that
\begin{equation}
   \mathfrak{U}_F^{\Delta(54)}=\Phi_{\Delta(54)}\,\mathrm{DFT}_{\Delta(54)}\,T_{\Delta(54)}\,\mathfrak{U}_F^{\Delta(27)}\,.
\end{equation}
The twiddle $T_{\Delta(54)}$ doubles $q$ when $b_1=1$, and doubles $r$ when also $p=0$. The phase $\Phi_{\Delta(54)}$ is a sequence of three controlled gates on the digits (\cref{tab:fft}),
\begin{equation}
Z_{(2)}=\mathrm{diag}(1,1,-1)\,,
\end{equation}
which flips the sign of the digit value 2. The circuit on $\ket{a}_{27}\ket{b}_4$ is shown in \cref{fig:fft_delta54}. The infidelities of the compiled stages of $\Delta(27)$ and $\Delta(54)$ are shown in \cref{fig:infid_fft_delta}. The hardest is $\mathrm{FFT}_{\mathbb{Z}_3\times\mathbb{Z}_3}$, which reaches $\mathcal{I}\le10^{-3}$ at $N=28$, while all other stages need at most ten layers.
\begin{figure}[t]
\centering
\includegraphics[width=\linewidth]{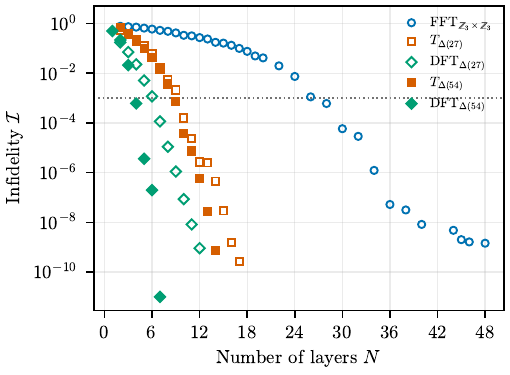}
\caption{Infidelity of the FFT stages of $\Delta(27)$ on $\ket{a}_{27}$ (open markers) and of $\Delta(54)$ (filled markers), with the stage colors of \cref{fig:fft_delta27,fig:fft_delta54}.}
\label{fig:infid_fft_delta}
\end{figure}

\begin{figure}[t]
\centering
\includegraphics[width=\linewidth]{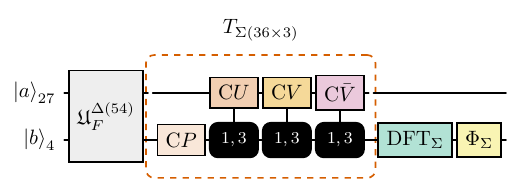}
\caption{Circuit implementation of $\mathfrak{U}_F$. The twiddle pieces $\mathrm{C}U$, $\mathrm{C}V$, and $\mathrm{C}\bar V$ act on $\ket{a}_{27}$ when $\ket{b}_4$ is in level 1 or 3, that is, when $b_0=1$ (black boxes), and $\mathrm{C}P$ and $\Phi_{\ds}$ are single-qudit phases on $\ket{b}_4$. In the labels, $\Sigma$ stands for $\ds$. Colors of $U$, $V$, $\bar V$ match \cref{fig:infid_fft_sigma108}.}
\label{fig:fft_sigma108}
\end{figure}
Finally, the FFT for $\ds$ starts from $\mathfrak{U}_F^{\Delta(54)}$, and
\begin{align}
   \mathfrak{U}_F&=\Phi_{\ds}\,\mathrm{DFT}_{\ds}\,T_{\ds}\,\mathfrak{U}_F^{\Delta(54)}\,,\nonumber\\
   T_{\ds}&=\mathrm{C}P\,\mathrm{C}U\,\mathrm{C}V\,\mathrm{C}\bar V\,,\nonumber\\
   \Phi_{\ds}&=\mathrm{C}Z\,,
   \label{eq:twiddle108}
\end{align}
where $\mathrm{C}$ applies the gate that follows it when its control in \cref{tab:fft} holds. On the bit $b_0$ the gates are $P=\mathrm{diag}(1,i)$ and $Z=\mathrm{diag}(1,-1)$. On $p=0$, $U$ multiplies $q+ir$, an element of the field $\mathbb{F}_9=\mathbb{F}_3[i]$, by~$-i$,
\begin{equation}
   U\ket{q,r}=\ket{r,-q}\,.
\end{equation}
On $p=1$ and $p=2$, the generator $V$ of \cref{sec:encoding} and its complex conjugate $\bar V$ act on $q$. Because they are applied under a control, their overall phase is not arbitrary, and the blocks are $iV=H_3$ and $i\bar V=-\bar H_3$.

\begin{figure}[t]
\centering
\includegraphics[width=\linewidth]{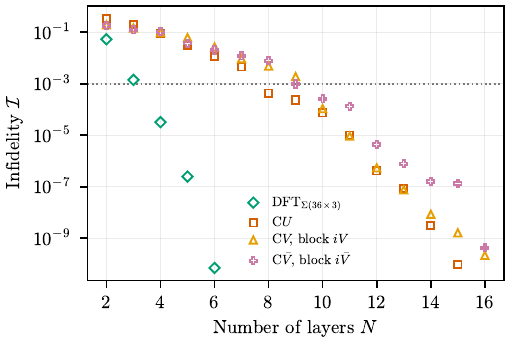}
\caption{Infidelity of the last stages of $\mathfrak{U}_F$ (cf.\ \cref{fig:fft_sigma108}).}
\label{fig:infid_fft_sigma108}
\end{figure}

Both $\mathrm{C}P$ and $\Phi_{\ds}$ act only on $b=3$, for every value of $a$. On the qudit register they are therefore single-qudit gates on $\ket{b}_4$, with no control on $\ket{a}_{27}$,
\begin{equation}
\mathrm{C}P=\mathrm{diag}(1,1,1,i)\,,\quad\Phi_{\ds}=\mathrm{diag}(1,1,1,-1)\,.
\end{equation} The circuit is shown in \cref{fig:fft_sigma108}. The diagonal stages $\Phi_{\Delta(27)}$, $\Phi_{\Delta(54)}$, $\mathrm{C}P$, and $\Phi_{\ds}$ are SNAP gates, on one cavity or joint. The twiddle pieces and $\mathrm{DFT}_{\ds}$ reach $\mathcal{I}\le10^{-3}$ with at most ten layers each (\cref{fig:infid_fft_sigma108}).

We assembled $\mathfrak{U}_F$ from these stages and checked that it block-diagonalizes both left and right multiplication into the 14 irreps of $\ds$. The one- and three-dimensional irreps come out with all copies of an irrep carried by the same matrices. In each of the two four-dimensional irreps, however, two of the four copies come out in a different basis. Each four-dimensional irrep occupies a block of 16 states, which holds four copies of the irrep. Our $\mathfrak{U}_F$ is therefore the Fourier transform of \cref{sec:generalized} up to a fixed unitary on two of the four copies in each of these blocks. This does not affect the Trotter step. The phase gate is constant on these blocks, since $f=18$ on all of their states (\cref{sec:phase}), and $\mathfrak{U}_{Tr}$ acts in the group-element~\mbox{basis}.

\section{The phase gate}\label{sec:phase}
After the Fourier transform the register is in the irrep basis, where $\mathfrak{U}_{\rm phase}$ acts as in \cref{eq:uphase}. Since $\Gamma$ is closed under inversion, $f(\rho)$ is real. Evaluating it on the 14 irreps, one finds that $f$ takes only five values,
\begin{equation}
f(\rho)\in\{0,\,12,\,18,\,24,\,36\}\,,
\end{equation}
and 70 of the 108 basis states share $f=18$, including all the states of the two four-dimensional irreps. These values correct the two irrational eigenvalues $2(9\pm\sqrt{3})$ quoted in Ref.~\cite{Gustafson:2024kym}, which should read 24 and~12.

The structure of $f$ follows from $\ds=\Delta(27)\rtimes\mathbb{Z}_4$. Since $\Delta(27)$ is normal and $V$ generates the quotient, the characters $\lambda_k(\omega^pC^qE^rV^s)=i^{ks}$ with $k=0,\dots,3$ are the four one-dimensional irreps of $\ds$. The eight three-dimensional irreps are $\three\otimes\lambda_k$ and $\bar{\three}\otimes\lambda_k$, where $\three$ is the defining representation. Only elements with $s=1$ or $s=3$ appear in $\Gamma$, nine of each, and we find
\begin{equation}
f=18-18\,c_\rho\cos\left(\frac{\pi k}{2}\right)\,,
\end{equation}
where $c_\rho=1$ for $\lambda_k$, $c_\rho=1/3$ for $\three\otimes\lambda_k$ and $\bar{\three}\otimes\lambda_k$, and $c_\rho=0$ for the four-dimensional irreps.

\begin{figure}[t]
\centering
\includegraphics{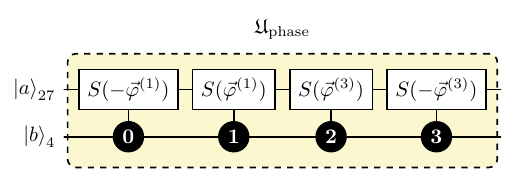}
\caption{Phase gate $\mathfrak{U}_{\rm phase}(\theta)$ of \cref{eq:phase_snap} on the irrep-basis register: SNAP gates on $\ket{a}_{27}$ controlled by $\ket{b}_4=0,1,2,3$.}
\label{fig:phase}
\end{figure}

To locate the irreps on the register, we compute on each output level of $\mathfrak{U}_F$ the eigenvalues of the class sums $\sum_{g\in\mathbb{C}_j}g$, which act on an irrep $\rho$ as $|\mathbb{C}_j|\,\chi_\rho(\mathbb{C}_j)/d_\rho$. For $b=0,\dots,3$ we find
\begin{align}
    \lambda_k&:\ a=0\,, & k&=(0,2,1,3)\,,\nonumber\\
    \three\otimes\lambda_k&:\ a=9,\dots,17\,, & k&=(1,3,2,0)\,,\nonumber\\
    \bar{\three}\otimes\lambda_k&:\ a=18,\dots,26\,, & k&=(1,3,2,0)\,,
    \label{eq:irrep_levels}
\end{align}
and the two four-dimensional irreps on $a=1,\dots,8$. As a result $\cos(\pi k/2)=(1,-1,0,0)$ on $b=0,\dots,3$ for $\lambda_k$ and $(0,0,-1,1)$ for the three-dimensional irreps. Up to the global phase $e^{18i\theta}$, the phase gate is then
\begin{align}
\mathfrak{U}_{\rm phase}(\theta)={}&S(-\vec\varphi^{(1)})\otimes\ket{0}\bra{0}_4+S(\vec\varphi^{(1)})\otimes\ket{1}\bra{1}_4\nonumber\\
&+S(\vec\varphi^{(3)})\otimes\ket{2}\bra{2}_4+S(-\vec\varphi^{(3)})\otimes\ket{3}\bra{3}_4\,,
    \label{eq:phase_snap}
\end{align}
with $\varphi^{(1)}_a=18\theta\,\delta_{a,0}$, and $\varphi^{(3)}_a=6\theta$ for $a\geq9$ and zero otherwise. This is a single JSNAP (\cref{fig:phase}). The factor $e^{-i\beta_E H_E\,\delta t}$ of a Trotter step $\delta t$, with $H_E$ the electric term of \cref{eq:hks} on one link, requires $\theta=-\beta_E\,\delta t$.
\section{Resource cost}\label{sec:resources}
We now combine the compiled pieces of \cref{sec:inverse,sec:mult,sec:fourier} into the cost of each primitive gate. The infidelities of consecutive pieces add approximately, and we take the infidelity of a product to be $\sum_i\mathcal{I}_i$.
\begin{table}[t]
\caption{Number of SNAP-D layers of each primitive gate for the budget $\epsilon$ of \cref{eq:budget}. $\mathfrak{U}_{\rm phase}$ and $\mathfrak{U}_{Tr}$ are exact and are each counted as one JSNAP gate. A piece controlled by a digit of a second $d=27$ register or, for $X_4$ and $X_4^2$, by the ququart of the other register, in $\mathfrak{U}_\times$, or by $\ket{b}_4$, in $T_{\Delta(54)}$ and $T_{\ds}$ of $\mathfrak{U}_F$, is counted with the depth of the uncontrolled piece (\cref{sec:hardware}).}
\label{tab:data}
\begin{tabular}{cccc}
\hline\hline
Primitive & $\epsilon=0.1$ & $\epsilon=0.01$ & $\epsilon=0.001$ \\ \hline
$\mathfrak{U}_{-1}$ & 32 & 42 & 49 \\
$\mathfrak{U}_{\times}$ & 121 & 150 & 173 \\
$\mathfrak{U}_{F}$ & 73 & 90 & 102 \\
$\mathfrak{U}_{\rm phase}$ & 1 & 1 & 1 \\
$\mathfrak{U}_{Tr}$ & 1 & 1 & 1 \\
\hline\hline
\end{tabular}
\end{table}
For each primitive we choose the depth of every compiled piece such that the total number of layers is minimal within the budget
\begin{equation}
    \sum_i\mathcal{I}_i\le\epsilon\,.
    \label{eq:budget}
\end{equation}
This gives the results in \cref{tab:data}. Each piece is compiled up to a global phase, which \cref{eq:fidelity} does not see. When the piece is controlled, this phase becomes a relative phase between the branches of the control, which exact SNAP gates remove. These SNAP gates and the diagonal stages count as one layer each, two in $\mathfrak{U}_\times$ and six in $\mathfrak{U}_F$.

We count each JSNAP of \cref{eq:joint_snap} as one layer, both for $\mathfrak{U}_{\rm phase}$ and $\mathfrak{U}_{Tr}$ (\cref{sec:trace,sec:phase}) and in every layer of the joint $\mathrm{C}\Uc$ circuit.

If only SNAP gates on one cavity conditioned on a single value of the other are available, each JSNAP costs four layers instead. For $\mathfrak{U}_{\rm phase}$ and $\mathfrak{U}_{Tr}$ this adds 15 layers to one Trotter step of a single plaquette with its four links, below 1\% of the total. The 12 joint $\mathrm{C}\Uc$ circuits of the step, however, have a JSNAP in every layer, and at $\epsilon=10^{-3}$ they would add about 950 layers, about 40\% of the total. The pieces of $\mathfrak{U}_F$ controlled by $\ket{b}_4$ and the digit-controlled pieces of $\mathfrak{U}_\times$ (\cref{sec:hardware}) also rely on JSNAP gates. The control of a digit-controlled piece holds on nine levels of $\ket{a}_{27}$, so with SNAP gates conditioned on a single level each of its layers would need about nine of them. The layer counts of this section therefore assume that the JSNAP is a native gate.

\begin{figure}[t]
\centering
\includegraphics[width=\linewidth]{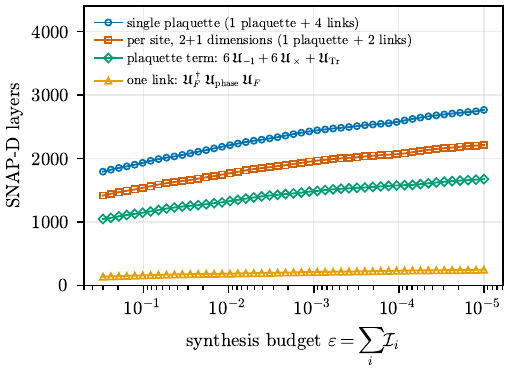}
\caption{Number of SNAP-D layers for one Trotter step versus the budget $\epsilon$ of \cref{eq:budget}: single plaquette with its four links, per site of a periodic 2+1-dimensional lattice, the plaquette term, and one link, as in \cref{tab:trotter}.}
\label{fig:cost_vs_eps}
\end{figure}

Finally, we have estimated the cost of one Trotter step. Following Ref.~\cite{Lamm:2019bik}, each plaquette requires six $\mathfrak{U}_{-1}$, six $\mathfrak{U}_\times$ and one $\mathfrak{U}_{Tr}$, and each link requires $\mathfrak{U}_F$, $\mathfrak{U}_{\rm phase}$ and $\mathfrak{U}_F^\dagger$. As a benchmark we take the smallest closed system, a single plaquette with its four links. We distribute the budget $\epsilon$ over all the compiled pieces of the step with the same rule. \Cref{tab:trotter} lists the resulting number of layers, together with the plaquette term and one link alone and the cost per site of a periodic lattice in 2+1 dimensions, with two links and one plaquette per site (see also \cref{fig:cost_vs_eps}). Since the budget is now shared by all pieces of the step, each piece has a smaller infidelity than in \cref{tab:data}. The step therefore needs more layers than the entries of \cref{tab:data}, each with the full budget $\epsilon$, summed with these multiplicities, which is the last row of \cref{tab:trotter}.

On a lattice of $N_s$ sites the errors of the sites add. With $N_{\rm site}(\epsilon)$ the per-site entry, the number of layers of the whole step at total error $\epsilon$ is
\begin{equation}
N_{\rm step}(\epsilon)=N_s\,N_{\rm site}(\epsilon/N_s)\,.
\label{eq:nstep}
\end{equation}
Since $N_{\rm site}$ grows by 5--15\% per factor of ten in $\epsilon$ between $\epsilon=0.1$ and $10^{-5}$, this grows only slightly faster than $N_s$. Our compiled pieces reach $\epsilon/N_s=10^{-5}$, the smallest budget we have evaluated, that is, $N_s=100$ sites at $\epsilon=10^{-3}$. Larger lattices need deeper compiled pieces, and beyond this range the scaling is an extrapolation.
\begin{table}[t]
\caption{Number of layers of one Trotter step and of its parts, with the budget $\epsilon$ of \cref{eq:budget} distributed over the compiled pieces of each entry.}
\label{tab:trotter}
\begin{tabular}{lccc}
\hline\hline
 & $\epsilon=0.1$ & $\epsilon=0.01$ & $\epsilon=0.001$\\ \hline
plaquette with four links & 1936 & 2206 & 2437\\
plaquette term alone & 1148 & 1326 & 1485\\
one link & 160 & 186 & 211\\
per site, 2+1 dimensions & 1540 & 1764 & 1960\\
weighted sum of \cref{tab:data} & 1507 & 1877 & 2153\\
\hline\hline
\end{tabular}
\end{table}

The cost grows slowly as $\epsilon$ decreases: going from $\epsilon=0.1$ to $10^{-3}$ adds about 26\% to the single-plaquette step. The plaquette term, through the 36 digit-controlled pieces $L_x$ and $L_x^{-1}$ (\cref{fig:mult_d27}) of its six $\mathfrak{U}_\times$, accounts for most of~the~cost.
\begin{figure}[t]
\centering
\includegraphics[width=\linewidth]{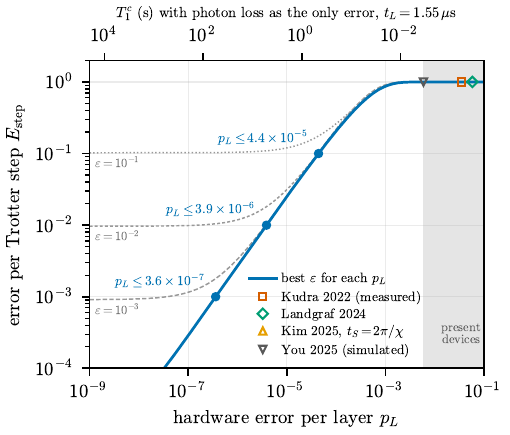}
\caption{Error $E_{\rm step}$ of \cref{eq:estep} per Trotter step of the single plaquette versus the hardware error $p_L$ per SNAP-D layer. Each gray curve has a fixed synthesis budget $\epsilon$: its error is set by $\epsilon$ at small $p_L$ and by $N(\epsilon)p_L$ at large $p_L$. The blue curve uses the $\epsilon$ that minimizes $E_{\rm step}$ at each $p_L$, and the points mark the largest $p_L$ that gives $E_{\rm step}\le0.1$, $0.01$, and $10^{-3}$. The top axis gives the cavity lifetime $T_1^c$ for which photon loss alone causes the error $p_L$ (\cref{sec:hardware}), with $t_L=1.55\,\mu$s.}
\label{fig:error_budget}
\end{figure}

The rule of \cref{eq:budget} treats the errors of the pieces as incoherent and adds them to first order. Population that leaks above level $d-1$ in one piece is counted as an error of that piece, but in a chained circuit the next piece acts on it and part of it can return to the logical levels. Coherent errors of the pieces, of order $\sqrt{\mathcal{I}_i}$ in operator norm, can add in amplitude~\cite{Kueng:2016whe}, and in the worst case the infidelity of $M$ pieces with equal errors is $M$ times larger than $\sum_i\mathcal{I}_i$. Since the same compiled circuits are repeated in every Trotter step, coherent errors can also add from step to step. The budgets of this section, and the error estimates of \cref{sec:hardware}, are therefore incoherent, first-order estimates.

\section{Hardware considerations}\label{sec:hardware}
We now relate the layer counts of \cref{sec:resources} to present hardware. We take each register to be a microwave cavity mode dispersively coupled to an ancilla transmon. The coupling $\frac{\chi}{2}\hat a^\dagger\hat a\,\sigma_z$ splits the transmon transition into photon-number-resolved lines separated by $\chi$~\cite{Schuster:2006vxu,Krastanov:2015rkt,Heeres:2015cnj}, and a SNAP gate must resolve neighboring lines, so its duration scales as $2\pi/\chi$. In three-dimensional cavities with $\chi/2\pi\approx0.5$--$8$~MHz, measured SNAP gates take 0.5--6~$\mu$s~\cite{Heeres:2015cnj,Kudra:2021gbu,Landgraf:2023ogf}. Displacements take 44--50~ns~\cite{Eickbusch:2021uod,Kudra:2021gbu}. The SNAP gate thus sets the duration of a layer.

The fidelities reported in these experiments are state fidelities. The only gate-level benchmark is an interleaved randomized-benchmarking error of 2.4--4.6\% for a Raman-driven, path-independent SNAP gate on a logical qubit~\cite{Reinhold:2019dqo}, and to our knowledge no process fidelity has been reported for a SNAP-D unitary on $d\geq4$ levels. Note also that our circuits apply SNAP phases on the lowest $d+8=35$ levels, while experiments have used nonzero phases on up to $d=18$ levels~\cite{Kudra:2021gbu}.

SRF cavities with a transmon ancilla reach photon lifetimes of 15--26~ms~\cite{Milul:2023nbc,Kim:2025ywx}. In these devices $\chi/2\pi\approx40$--$100$~kHz, so that $2\pi/\chi\approx10$--$25~\mu$s. Floquet-enhanced SNAP gates combined with optimal control have been proposed that reduce the duration to 1.5--10~$\mu$s in simulations at $\chi/2\pi=140$~kHz, comparable to these dispersive shifts~\cite{You:2025efu}. These simulations apply a phase $\pi$ to $\ket{0}$ only, in a cavity truncated to five levels, and the duration of a SNAP gate with arbitrary phases on 35 levels is unknown.

With one SNAP gate and one 50~ns displacement per layer, applied serially, one Trotter step of a single plaquette takes 1.1--1.3~ms for the fastest measured SNAP gate of 0.5~$\mu$s~\cite{Kudra:2021gbu}, 4.1--5.1~ms for the 2.06~$\mu$s gate of Ref.~\cite{Landgraf:2023ogf}, and 27--34~ms for a SNAP of duration $2\pi/\chi=14~\mu$s at the dispersive shift $\chi/2\pi=71$~kHz of Ref.~\cite{Kim:2025ywx}, for $0.1\ge\epsilon\ge10^{-3}$, without idle, measurement, and reset times. Preparing the initial state and reading out 27 levels add to the time of a simulation, but not of a Trotter~step.

A more direct comparison uses the error per layer. If each SNAP-D layer has a hardware error $p_L$, the total error of one Trotter step of the plaquette is approximately
\begin{equation}
    E_{\rm step}=1-(1-\epsilon)\,e^{-N(\epsilon)p_L}\,,
    \label{eq:estep}
\end{equation}
where $N(\epsilon)$ is the number of layers at the synthesis budget $\epsilon$ (\cref{fig:cost_vs_eps}). Minimizing over $\epsilon$ (\cref{fig:error_budget}), $E_{\rm step}\le0.1$, $0.01$, and $10^{-3}$ require $p_L\le4.4\times10^{-5}$, $3.9\times10^{-6}$, and $3.6\times10^{-7}$, respectively.

Present hardware is far from these values. Ref.~\cite{Kudra:2021gbu} measured the fidelities $F$ of eight states prepared with $N_S$ SNAP gates and displacements, and the median of $(1-F)/N_S$ over these states gives $p_L\approx3.5\times10^{-2}$, an estimate from states with few photons. For the other devices we estimate $p_L$ from the reported gate durations and coherence times. We include the decay and the dephasing of the transmon during the SNAP gate, as in Ref.~\cite{Heeres:2015cnj}, and photon loss during the layer,
\begin{equation}
    p_L\approx t_S\left(\frac{1}{2T_1^q}+\frac{1}{2T_2^q}\right)+\frac{\bar n\,t_L}{T_1^c}\,,
    \label{eq:pl}
\end{equation}
where $t_S$ and $t_D$ are the SNAP and displacement durations, $t_L=t_S+t_D$ is the duration of a layer, $T_1^q$ and $T_2^q$ are the lifetime and the Ramsey dephasing time of the transmon, which is not echoed during a SNAP gate, $T_1^c$ is the cavity lifetime, and $\bar n\approx13$ is the mean photon number of the logical levels of $\ket{a}_{27}$, since a Fock state $\ket{n}$ decays at the rate $n/T_1^c$~\cite{Wang:2008fock}. We assume that a JSNAP gate has the same $p_L$ as a SNAP gate on one cavity. This gives $p_L\approx5.8\times10^{-2}$ for the measured SNAP of Ref.~\cite{Landgraf:2023ogf} and $0.21$ for a SNAP of duration $2\pi/\chi$ with the parameters of Ref.~\cite{Kim:2025ywx}. A simulated Floquet SNAP with optimal control and assumed coherence times gives $p_L\approx6\times10^{-3}$~\cite{You:2025efu}. An error of $10^{-2}$ per step is thus about four orders of magnitude in $p_L$ away from the values for measured gates, and three orders away from the simulated one.

Simulating photon loss as an amplitude-damping channel during each layer of five compiled circuits, we find that their infidelity follows \cref{eq:estep} to within 1\% for $t_L/T_1^c\le10^{-4}$, with $\epsilon$ replaced by the infidelity without loss, $N(\epsilon)$ by the depth of the circuit, and $p_L$ by the cavity term of \cref{eq:pl}. Photon loss alone therefore requires $T_1^c\ge\bar n\,t_L/p_L$, which for $t_L=t_S+t_D=1.55~\mu$s, with the 1.5~$\mu$s SNAP gate of Ref.~\cite{You:2025efu}, is 0.46, 5.2, and 56~s for $E_{\rm step}\le0.1$, $0.01$, and $10^{-3}$ (top axis of \cref{fig:error_budget}).

These estimates include photon loss only in the register that is acted on. An idle $d=27$ register with $T_1^c=20$~ms loses a photon with probability $\bar n\,t_L/T_1^c\approx3.6\times10^{-4}$ during a layer of $t_L=0.55~\mu$s, the fastest measured SNAP gate with one displacement, about 100 times more than the $3.9\times10^{-6}$ needed for $E_{\rm step}\le0.01$. This is for one idle register, and with serial gates about three of the four $d=27$ registers of the plaquette are idle in each layer, which gives about $1.1\times10^{-3}$. Equivalently, if all four $d=27$ registers lose photons at the same rate, $E_{\rm step}\le0.01$ requires $T_1^c\approx21$~s at $t_L=1.55~\mu$s instead of 5.2~s. The transmon term of \cref{eq:pl} must also reach $3.9\times10^{-6}$, which at $t_S=1.5~\mu$s requires $T_1^q=T_2^q\approx0.4$~s. Idle registers must therefore be protected, for example by storing them in longer-lived modes or by error correction. Switching off the dispersive interaction of an idle mode with its transmon by flux tuning~\cite{Valadares:2023ondemand}, or dynamically decoupling it by driving or echoing the transmon~\cite{Crane:2024tlj,Maiti:2026ancilla,Arrazola:2025ddcqed}, suppresses the dephasing and the photon loss that the transmon causes, but not the intrinsic photon loss of the cavity.

We have also checked how sensitive the same five circuits are to control errors. Independent Gaussian errors of standard deviation $\sigma$ on every SNAP phase increase the infidelity by $(0.96$--$0.99)\,N\sigma^2$, and relative errors of the amplitude or the phase of every displacement increase it by $(3$--$7)\,N\sigma^2$. An error per layer of $3.9\times10^{-6}$, as needed for $E_{\rm step}\le0.01$, therefore requires SNAP phases accurate to about 2~mrad and displacements accurate to~about~$10^{-3}$. We have also assumed ideal SNAP and displacement gates. The self-Kerr of a mode and the second-order dispersive shift during a SNAP gate are diagonal in the Fock basis and can be absorbed into its phases. The self-Kerr during the displacements and the static cross-Kerr between modes that share a transmon, however, act in every layer and would have to be included in the compilation or~cancelled.

The controlled pieces require the JSNAP of \cref{eq:joint_snap}. A two-cavity gate of this type, a 2~$\mu$s pulse selective on nine joint Fock states, has implemented a controlled-$Z$ (CZ) gate with an intrinsic fidelity of 0.89~\cite{Xu:2020erx}. The compiled pieces controlled by $\ket{b}_4$ apply SNAP phases on 35 levels of $\ket{a}_{27}$ and need $35\times4=140$ lines, one for each joint photon number $(a,b)$, while the exact diagonal gates need $27\times4=108$. For this the lines $\chi_a a+\chi_b b$ must be non-degenerate, for example with $\chi_a=4\chi_b$, and we expect the duration to be set by the smallest line spacing. With four times as many tones as a SNAP gate on $\ket{a}_{27}$, the spectrum is more crowded and the drive power is larger, so a JSNAP may take longer than a single-cavity SNAP. The layer counts of \cref{sec:resources} do not account for this.

The pieces of $\mathfrak{U}_\times$ on the $d=27$ qudits are instead controlled by the digits $p$, $q$, $r$ of a second $d=27$ register. A piece controlled by the value $v$ of the digit $p$ acts as $\Pi_v\otimes U+(\mathbb{1}-\Pi_v)\otimes\mathbb{1}$, where $\Pi_v$ projects $\ket{a}_{27}$ onto the nine levels with $p=v$. With JSNAP gates on the two $d=27$ cavities it can be compiled as a single circuit with shared $D(\alpha_k)$ on $\ket{a'}_{27}$, in the same way as $\mathrm{C}\Uc$. This JSNAP must resolve $27\times35=945$ lines $\chi_a a+\chi_{a'}a'$, counting the eight guard levels of $\ket{a'}_{27}$. With, for example, $\chi_a=35\chi_{a'}$ the smallest line spacing is $\chi_{a'}$, but the lines span $944\chi_{a'}$, about 27 times the span of a SNAP gate on one cavity. For $\chi_{a'}/2\pi=0.5$~MHz, the smallest shift of the measured SNAP gates, the span is already 470~MHz and $\chi_a/2\pi\approx18$~MHz. A JSNAP on two $d=27$ cavities will therefore need a smaller $\chi_{a'}$, and a longer duration, than a SNAP gate on one cavity. Since these pieces account for most of the layers of a Trotter step, the step durations given above are lower bounds. The shifts $X_4$ and $X_4^2$ of $\mathfrak{U}_\times$ are controlled by the ququart of the other register and need a JSNAP on two ququarts. We assume that every pair of registers that a gate acts on shares an ancilla transmon, and we count no SWAP or routing layers. With three or more $d=27$ registers on one transmon the ratios of dispersive shifts multiply, so a plaquette will need several transmons, and routing between them would add to the counts of \cref{tab:trotter}.

\section{Outlook}\label{sec:conclude}
In this paper we have constructed primitive gates on a register of a quheptacosadit and a ququart for the simulation of a pure SU(3) gauge theory via the discrete subgroup $\ds$. The inverse and multiplication gates are built from a conjugation gate $\Uc$ controlled by the value of $\ket{b}_4$. The trace and phase gates are diagonal and each is a single JSNAP on $\ket{a}_{27}\ket{b}_4$, and the Fourier transform follows the qutrit and qubit construction of Ref.~\cite{Murairi:2024xpc}.

We have then compiled every piece into SNAP-D layers. With the budget $\epsilon$ of \cref{eq:budget}, one Trotter step of a single plaquette with its four links requires 1936 to 2437 layers for $10^{-3}\le\epsilon\le0.1$. The number of layers grows roughly logarithmically with $1/\epsilon$ (\cref{fig:cost_vs_eps}), so the synthesis error can be made small compared to the hardware error at a modest increase in depth. In our decomposition the multiplication gate $\mathfrak{U}_\times$ requires the most layers.

As discussed in \cref{sec:hardware}, these layer counts correspond to milliseconds per Trotter step even for the fastest measured SNAP gates, and an error of $10^{-2}$ per step requires an error per layer of about $4\times10^{-6}$. The most direct improvement is a faster SNAP gate at the dispersive shifts of SRF cavities~\cite{Landgraf:2023ogf,You:2025efu}. The first hardware milestones are SNAP gates on about 35 levels of an SRF cavity and a JSNAP gate that resolves all 140 lines of the joint photon numbers of a $27\times4$ register with its guard levels. The pieces of $\mathfrak{U}_\times$ also need a JSNAP gate on two $d=27$ cavities, which has not been demonstrated (\cref{sec:hardware}).

Other native gate sets could reduce the depth further. Pulse-level optimal control~\cite{Heeres:2016ucv} outperforms SNAP-D and ECD decompositions by factors of 2--12 in simulations at small $d$~\cite{Kurkcuoglu:2024cfv}. The duration of ECD gates is not limited to $2\pi/\chi$~\cite{Eickbusch:2021uod}, which may favor them at SRF dispersive shifts despite their larger gate count. On a transmon qudit, multi-tone spin rotations reach arbitrary unitaries in $\mathcal{O}(d)$ layers in numerical studies up to $d=10$~\cite{Champion:2024wlh}. Since most of our pieces are permutations, gate sets with rotations between arbitrary pairs of Fock levels~\cite{Valadares:2026zih} could write a permutation of $d$ levels as at most $d-1$ transpositions. Whether this lowers the depth is open, since sideband-based shift gates have so far required a depth comparable to generic unitaries~\cite{Huang:2026nbs}.

Other entangling interactions between cavity modes have been demonstrated, among them engineered beamsplitters~\cite{Gao:2019eswap,Chapman:2023bs,Lu:2023bs}, also between two modes of an SRF cavity that share one transmon~\cite{Kim:2025ywx}, and a Raman-assisted cross-Kerr interaction~\cite{Copetudo:2026cphase}. The unitary $e^{-igt\,\hat n_a\hat n_b}$ of the latter is a JSNAP with $\theta_{a,b}\propto ab$, which has so far been used as a controlled-phase gate on the lowest photon numbers. A beamsplitter does not fit the SNAP-D ansatz, and compiling the pieces with it would need a new search.

In this work each piece was compiled separately, apart from $\mathrm{C}\Uc$. Pieces that share a control could also be compiled as one circuit in the same way: the two pieces of each $L_x^{y}$, and $\mathrm{C}U$, $\mathrm{C}V$, and $\mathrm{C}\bar V$, which act on the blocks $p=0,1,2$ of $\ket{a}_{27}$ when $b_0=1$. The layer counts of \cref{sec:resources} are therefore those of our decomposition, and they may be lowered in this way. Consecutive pieces could also be compiled as one circuit. The clearest case is the kinetic term on each link, $\mathfrak{U}_F^\dagger\,\mathfrak{U}_{\rm phase}(\theta)\,\mathfrak{U}_F$, which is a single unitary on the $27\times4$ register, although the compiled circuit would then depend on $\theta$. We leave the compilation of consecutive pieces as one circuit to future~work.

Coherent synthesis errors may accumulate faster than the first-order estimate of \cref{eq:budget} (\cref{sec:resources}). The optimization from random starting points already gives several inequivalent circuits of similar depth for each piece, and choosing among them, as in randomized compiling, may make these errors incoherent~\cite{Hastings:2016kwk,Campbell:2017rzl,Wallman:2015uzh}. Synthesis errors in $\mathfrak{U}_{-1}$ and $\mathfrak{U}_\times$ also violate Gauss's law, which can be used for error detection and mitigation~\cite{Stryker:2018efp,Halimeh:2019svu,Lamm:2020jwv}. The logical levels are the lowest Fock states, so the present encoding has no protection against photon loss. Error-corrected SNAP gates have been demonstrated on an encoded qubit~\cite{Reinhold:2019dqo}, and combining bosonic error correction with group-valued registers remains to be explored.

Looking forward, primitive gates on qudits should be constructed for the larger subgroups $\dsa$ and $\dsb$, whose qubit circuits are known~\cite{Perez:2025cxl,Gustafson:2026bkx}. Both contain $\Delta(27)$ as a normal subgroup, so registers of dimension $27\times8$ and $27\times24$ and the conjugation construction of \cref{sec:inverse} may carry over. Larger subgroups, such as $\Sigma(360\times3)$~\cite{Alexandru:2021jpm}, will have lower discretization errors even if their circuits are deeper. It will also be interesting to investigate how to incorporate Wilson or staggered fermions in such a qudit encoding, building on the primitive gates for fermions of Ref.~\cite{Hidalgo:2026saa}.
\begin{acknowledgments}
DB acknowledges funding from the European Union (EU) Next
Generation EU (NGEU) - National Recovery and Resilience Plan (NRRP) – Mission 4 Component 1,
Investment N.4.1 - CUP N. I51J23000260007 (PhD
Cycle XXXIX, Ministerial Decree no. 118/2023) and DB gratefully acknowledges SQMS for the financial support and Fermilab for its hospitality.
HL and EM were supported by the U.S. Department of Energy, Office of Science, National Quantum Information Science Research Centers, Superconducting Quantum Materials and Systems Center (SQMS), under Contract No.\ 89243024CSC000002. Fermilab is operated by Fermi Forward Discovery Group, LLC under Contract No.\ 89243024CSC000002 with the U.S.\ Department of Energy, Office of Science, Office of High Energy Physics.
Claude was used to assist with code development, numerical checks, drafting, and \mbox{editorial}~\mbox{review}.
\end{acknowledgments}

\section*{Data availability}
The compiled SNAP-D circuits as gate lists, the compilers, the scripts that re-evaluate their fidelities on 120 Fock levels and compute \cref{tab:data,tab:trotter} and the figures, and the scripts that check the group-theoretic results of this paper (the electric-term spectrum of the phase gate, the trace classes, and the swap counts) are available at \url{https://github.com/hlammiv/s108_heterogeneous_qudits_code}.

\bibliography{references}
\end{document}